\documentclass[trackchanges, twocolumn]{aastex701}
\usepackage{amsmath}
\usepackage{bm}
\usepackage[normalem]{ulem}

\usepackage{float}

\begin{document}

\title{Magnetic Reconnection with a Guide Field as a Mechanism for X-Ray and Infrared Flares from Sagittarius~A*}

\author[orcid=0000-0002-0947-569X,sname='Sánchez-Maes']{Sophia Sánchez-Maes}
\affiliation{Klipsch School of Electrical and Computer Engineering, New Mexico State University, Las Cruces, NM 88001, USA}
\affiliation{Institute for Research in Electronics and Applied Physics, University of Maryland, College Park, MD 20742, USA}
\email[show]{sophias@nmsu.edu}  

\author[orcid=0000-0001-5121-1594, sname=Chernoglazov]{Alexander  Chernoglazov}
\affiliation{Department of Astrophysical Sciences, Princeton University, Princeton, NJ 08544, USA}
\affiliation{Institute for Advanced Study, Princeton, NJ 08540, USA}
\email{sc1370@princeton.edu}

\author[orcid=0000-0001-7801-0362, sname='Philippov']{Alexander Philippov} 
\affiliation{Kavli Institute for Particle Astrophysics and Cosmology and Department of Physics, Stanford University, Stanford, CA 94305, USA}
\affiliation{Department of Physics, University of Maryland, College Park, MD 20740, USA}
\email{sashaph@umd.edu}

\author[orcid=0009-0001-1040-4784, sname='Gail']{Braden Seefeldt-Gail} 
\affiliation{David A. Dunlap Department of Astronomy \& Astrophysics,
University of Toronto, Toronto, ON M5S 3H4, Canada}
\email{braden.gail@mail.utoronto.ca}

\author[orcid=0009-0009-4202-5525, sname='Woznichak']{Sophia Woznichak} 
\affiliation{Institute for Research in Electronics and Applied Physics, University of Maryland, College Park, MD 20742, USA}
\email{swoznich@umd.edu}

\author[orcid=0000-0002-7301-3908, sname='Ripperda']{Bart Ripperda} 
\affiliation{Canadian Institute for Theoretical Astrophysics, Toronto, ON M5S 3H8, Canada}
\affiliation{Department of Physics, University of Toronto, Toronto, ON M5S 1A7, Canada}
\affiliation{David A. Dunlap Department of Astronomy \& Astrophysics,
University of Toronto, Toronto, ON M5S 3H4, Canada}
\affiliation{Perimeter Institute for Theoretical Physics, Waterloo, ON N2L 2Y5, Canada}
\email{ripperda@cita.utoronto.ca}

\author[orcid=0000-0002-9156-2249, sname='von Fellenberg']{Sebastiano D. von Fellenberg}
\affiliation{Max-Planck-Institute for Extraterrestrial Physics,Garching,  D-85748 Germany}
\affiliation{Canadian Institute for Theoretical Astrophysics, Toronto, ON M5S 3H8, Canada}
\email{sebastiano.v.f@gmail.com}

\begin{abstract}
Sagittarius A* (Sgr A*), the supermassive black hole at the center of the Milky Way, exhibits flares at infrared (IR) and X-ray wavelengths. Although every X-ray flare is accompanied by an IR counterpart, many IR flares lack detectable X-ray emission. The origin of this asymmetry remains unclear. We investigate whether magnetic reconnection with a guide field can power these flares and whether different values of the guide-to-reconnecting field ratio, $B_g/B_0$, can naturally explain the observed dichotomy. Using three-dimensional particle-in-cell (PIC) simulations of magnetic reconnection, we show that the guide field strength strongly influences the nonthermal particle spectrum, the pitch-angle distribution, and the resulting synchrotron emission. In simulations with a weak guide field, the electron spectrum develops a hard power-law tail with index $p \approx 2$ at electron Lorentz factors $\gamma \gtrsim \sigma_e$, where $\sigma_e$ is the electron magnetization. The resulting synchrotron spectrum rises in the X-ray band, in tension with the observed flare spectra. When the guide field is comparable in strength to the reconnecting field, the electron spectrum steepens to $p \approx 3.5$, yielding a nearly flat synchrotron spectrum consistent with the observed slopes of bright X-ray flares. Stronger guide fields are expected to suppress acceleration to X-ray-emitting energies, potentially producing IR-only flares. Our results suggest that the local magnetic geometry of reconnection layers may determine whether Sgr A* flares develop an X-ray component.
\end{abstract}


\section{Introduction}

Sagittarius A* (Sgr A*), the supermassive black hole at the center of the Milky Way, exhibits daily flaring activity across a broad range of wavelengths, from radio to X-rays. Infrared (IR) flares occur multiple times per day \citep{genzel2003near, vonfellenberg2025first,  yusef2025nonstop, Michail2026}, whereas X-ray flares occur roughly once per day as brief, intense enhancements above the quiescent flux \citep{neilsen2013chandra, neilsen2015bright}. Observations reveal a clear hierarchy: every X-ray flare is accompanied by an IR counterpart, but not all IR flares produce detectable X-ray emission \citep{boyce2019simultaneous}. Astrometric measurements by the GRAVITY Collaboration further show that bright IR flares originate in compact regions orbiting within $\lesssim 15 r_g$ of the black hole \citep{gravity2018detection}. If the IR and X-ray flares share a common origin, these observations require a process capable of producing variable high-energy emission in a compact region.

A leading interpretation attributes these flares to synchrotron radiation from nonthermal electrons \citep{doddseden2009evidence, ponti2017powerful}. For magnetic field strengths of tens of gauss \citep{vonfellenberg2025first}, as inferred near Sgr A*, synchrotron emission in the $2$--$10\,\mathrm{keV}$ band requires electron Lorentz factors $\gamma\sim10^5$. The absence of a spectral cutoff in the hard X-ray band further suggests that the electron distribution extends to at least $\gamma_{\rm max}\sim10^6$ \citep{ponti2017powerful}. Phenomenological models often treat $\gamma_{\rm max}$ as a free parameter. Identifying a physical mechanism capable of producing such energetic particles in magnetized plasmas near Sgr A* remains a central challenge.

Magnetic reconnection is a promising candidate because it can rapidly convert magnetic energy into particle kinetic energy in relativistic plasmas \citep{sironi2014relativistic, guo2014, werner2016extent}. It has been proposed as a source of high-energy emission in black hole magnetospheres and accretion flows \citep[e.g.,][]{bransgrove2021magnetic, hakobyan2023radiative, Galishnikova2023}. General relativistic magnetohydrodynamic (GRMHD) simulations of accretion flows naturally produce current sheets, providing potential sites for reconnection \citep[e.g.,][]{Ripperda2020, ripperda2022black}.

Our understanding of particle acceleration in relativistic reconnection has advanced substantially over the past decade. In two-dimensional (2D) particle-in-cell (PIC) simulations, however, rapid energization is typically limited to electron Lorentz factors $\gamma\sim\sigma_e$, where $\sigma_e=B^2/(4\pi n_em_ec^2)$ is the upstream electron magnetization \citep[e.g.,][]{werner2016extent}. Here, $B$ and $n_e$ are the upstream magnetic field strength and electron number density, respectively. Secondary acceleration of particles trapped in plasmoids is generally too slow to overcome synchrotron cooling at the energies required to produce X-ray flares \citep{Hakobyan2021plasmoids}. Three-dimensional (3D) reconnection introduces additional acceleration pathways. In particular, particles can escape from finite-size flux ropes into the upstream region, enabling rapid acceleration to $\gamma\gg\sigma_e$ \citep{zhang2021fast, zhang2023origin, chernoglazov2023high}. For antiparallel reconnection without a guide field, however, this process can produce particle spectra with power-law slopes that are too hard to explain Sgr A* flare observations (see below).

In this work, we investigate how the guide field strength regulates particle acceleration in 3D relativistic reconnection. Using PIC simulations, we systematically vary the ratio of the guide field to the reconnecting field, $B_g/B_0$, spanning the negligible guide field of the equatorial current sheet to the substantial guide fields expected at flux-tube boundaries (Section~\ref{sec:accretion}), and examine its effects on particle energy spectra, maximum Lorentz factors, and pitch-angle distributions. Previous studies have shown that guide fields steepen the spectra produced by relativistic reconnection \citep{wernerUzdensky2017nonthermal, guo2021magnetic, french2023particle} and introduce energy-dependent pitch-angle anisotropy \citep{comisso2023pitch, comisso2024concurrent}. Here, we quantify these effects in a setup tailored to reconnection near Sgr A*, compute the resulting synchrotron spectra, and connect them to the observed IR and X-ray flare populations.

During the final stages of manuscript preparation, \citet{Karavola2026} reported three-dimensional simulations of reconnection with a guide field that yielded results consistent with ours. 
%Their study provides a more detailed analysis of particle acceleration following escape from flux ropes, whereas we focus on the implications for Sgr A* flares.

%Our goal is to identify the conditions under which reconnection can reproduce the full range of observed Sgr A* flare behavior.

\section{Reconnection within the Orbiting Hotspot Model of Sgr A* Flares}
\label{sec:accretion}

Observations suggest that Sgr A* flares originate in compact, orbiting emission regions near the event horizon \citep{gravity2018detection}. A viable acceleration mechanism must therefore operate within these localized structures and account for both simultaneous infrared and X-ray flares and infrared flares without detectable X-ray counterparts \citep{abuter2021constraining}. In this section, we discuss two scenarios for the formation of the reconnection layers seen in GRMHD simulations of accretion flows. For each scenario, we describe the expected magnetic field geometry and assess whether it can support the particle acceleration required to explain the observed IR and X-ray flares.

\begin{figure}
    \centering
    \includegraphics[width=\columnwidth]{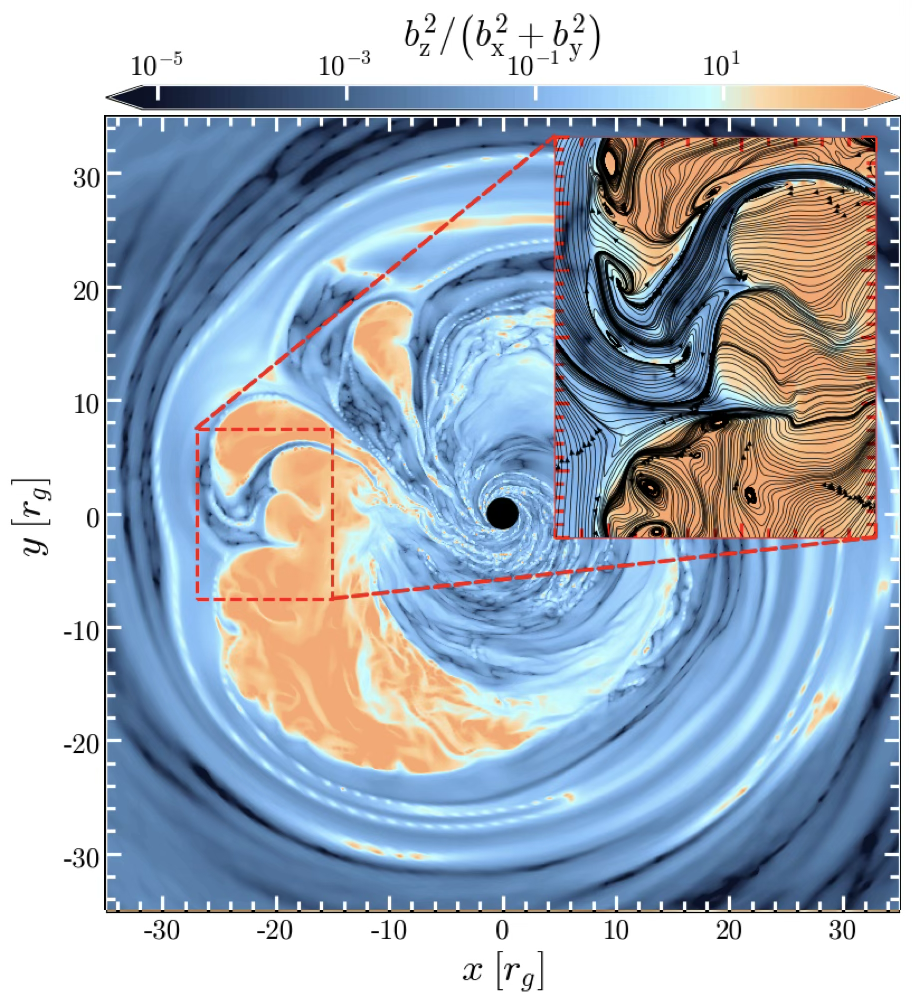}
    \caption{Top-down view of the magnetic field structure in a magnetically arrested accretion flow, with an orbiting flux tube highlighted in red (B. Seefeldt-Gail et al., in preparation). The inset shows current sheets generated by Rayleigh--Taylor instabilities at the interface between the flux tube and the surrounding accretion flow. The black field lines show in-plane magnetic field. We study reconnection in these small-scale current sheets using kinetic particle-in-cell simulations.}
    \label{fig:grmhd}
\end{figure}

High-resolution GRMHD simulations of accretion flows have identified a plausible reconnection site in the equatorial current sheet that forms episodically during magnetic flux eruptions in magnetically arrested disks, where reconnection proceeds with a negligible guide field \citep{Ripperda2020, ripperda2022black}. In the active phase of an eruption, these current sheets form in plasma with very high magnetization, $\sigma\gg1$. Under these conditions, reconnection is expected to produce a hard particle distribution function, ${\rm d}N/{\rm d}\gamma\propto\gamma^{-p}$, with $p\sim1$ below $\gamma\sim\sigma$ and $p\sim2$ for $\gamma\gtrsim\sigma$. These distributions would yield rising synchrotron spectra in the X-ray band, $\nu F_\nu\propto\varepsilon^2 f_\varepsilon\propto\varepsilon^{\alpha}$, with $\alpha\simeq0.5$--$1$ {\citep[e.g.][]{Rybicki1979}}. Here $f_\varepsilon=dn_\varepsilon/d\varepsilon$ is the distribution function of photons with energy $\varepsilon$. Although a model with $\alpha \approx 1/2$ may account for the most extreme X-ray flares \citep[see, e.g.][]{haggard2019chandra,scepi2022sgr}, it does not naturally explain why infrared-only flares and weaker X-ray flares are so common. Observed X-ray flare spectra are generally consistent with $-0.5 \lesssim \alpha \lesssim 0$, with $\alpha \approx 0$ for the brightest flares \citep{Sumners2026}. This suggests that the highly magnetized equatorial current sheet is unlikely to be the dominant site of production of observed Sgr~A* flares. An alternative is ``precursor'' reconnection preceding or at the onset of flux eruptions \citep{Nalewajko2024}, which may operate at substantially lower magnetization. Our simulations constrain this scenario for $\sigma\gtrsim2$.

GRMHD simulations of magnetically arrested accretion flows show that large-scale structures with strong vertical magnetic field, flux tubes, are expelled from the magnetic reconnection layer near the horizon during flux eruptions \citep{porth2021flares, ripperda2022black, dexter2020sgr}, subsequently orbiting within the disk. Their interaction with the dense disk plasma excites magnetic Rayleigh--Taylor modes \citep{ripperda2022black, zhdankin2023particle}. Dense plasma penetrates the magnetized cavities in finger-like structures (see Fig.~\ref{fig:grmhd} for a snapshot of an equatorial cut through a GRMHD simulation that contains a flux tube; B. Seefeldt-Gail et al., in preparation), distorting the magnetic field and producing sharp magnetic field gradients. This process continuously generates current sheets along the flux-tube boundaries, enabling dissipation of the tubes' magnetic energy \citep{ zhdankin2023particle}. The interaction between a flux tube and the surrounding disk thus sustains  ``reconnection engines'' over the structure's orbital lifetime. Reconnection along these boundaries occurs in the presence of a substantial guide field, supplied by the strong vertical magnetic field within the flux tube and the nonzero vertical field in the surrounding disk. In this picture, flare emission is powered by a sequence of reconnection events distributed along the unstable boundary of an orbiting flux tube.

We now consider how such reconnection events can accelerate particles to the energies required for IR and X-ray synchrotron emission. The characteristic energy of synchrotron photons emitted by ultrarelativistic particles is $\varepsilon_{\rm ph}(\gamma)=0.29\hbar(3/2)\gamma^2eB/(m_ec)$, where $e$ is the elementary charge, $m_e$ is electron mass and $c$ is the speed of light. This implies that IR photons are emitted by electrons with Lorentz factors
\begin{equation}
\gamma_{\rm IR}\sim2\times10^{3}
\left(\frac{B}{30\,\mathrm{G}}\right)^{-1/2}
\left(\frac{\lambda_{\rm IR}}{2.2\,\mu\mathrm{m}}\right)^{-1/2},
\end{equation}
comparable to the electron magnetization, $\sigma_e\sim10^3$, expected if reconnection occurs at flux-tube boundaries, where ion magnetization, $\sigma_i \equiv \sigma_e m_e/m_i\approx1$ (B. Seefeldt-Gail et al., in preparation). These particles are likely accelerated during the injection phase, when they undergo rapid initial energization in and near the X-points of current sheets \citep[e.g.,][]{sironi2014relativistic, zhdankin2023particle}, which operates on microscopic spatial and temporal scales and is therefore effectively instantaneous on flare timescales. Reaching the Lorentz factors required for X-ray emission,
\begin{equation}
\gamma_{\rm X}\sim10^{5}
\left(\frac{B}{30\,\mathrm{G}}\right)^{-1/2}
\left(\frac{\varepsilon_{\rm X}}{2\,\mathrm{keV}}\right)^{1/2},
\end{equation}
requires acceleration far beyond $\sigma_e$. This can occur through the three-dimensional free-acceleration phase, in which particles escape from plasmoids or flux ropes within the current sheet and gain energy from the reconnection electric field as they bounce between the two converging upstream regions \citep{zhang2021fast, chernoglazov2023high, Karavola2026}. 

The characteristic acceleration time in the free-acceleration phase is $t_{\rm acc}\sim10\rho_e(\gamma)/c$, where $\rho_e(\gamma)=\gamma m_ec^2/eB$ is the particle Larmor radius in the reconnecting magnetic field. The factor of $10$ corresponds to $1/\beta_{\rm rec}$, where $\beta_{\rm rec}$ is the reconnection rate. This acceleration is sufficiently rapid that synchrotron cooling becomes competitive only when particles reach Lorentz factors near the synchrotron burnoff limit, $\gamma_{\rm syn}=(4\pi|e|\beta_{\rm rec}/(\sigma_T B))^{1/2}\approx10^7$, where $\sigma_T$ is the Thomson cross section \citep[e.g.,][]{Cerutti2013}. This implies that the acceleration of X-ray-emitting electrons in reconnection is not significantly affected by cooling. In the simulations presented below, we explicitly exclude the radiation drag force from the dynamics of particles.  %\red{For particles with relatively low Lorentz-factors synchrotron cooling remains dynamically unimportant and only starts to affect the acceleration efficiency when the synchrotron drag force $P_{\rm sync} \propto B^2\gamma^2$ balances the accelerating force $e\beta_{\rm rec}B$, corresponding to the synchrotron burnoff limit $\gamma_{\rm syn}=(4\pi|e|\beta_{\rm rec}/\sigma_T B)^{1/2}$, where $\sigma_T$ is the Thomson cross section \citep[e.g.,][]{Cerutti2013}.} Below the corresponding synchrotron burnoff limit, this acceleration time is shorter than the synchrotron cooling time (REF).

As we show below, increasing the guide field strength progressively suppresses this free acceleration channel \citep[see also,][]{Karavola2026}. The guide-field dependence offers a possible explanation for the diversity of Sgr A* flares within a single physical framework. Reconnection in flux tubes at different radii may proceed with different ratios of guide to reconnecting magnetic field strength. Strong guide fields can suppress acceleration to X-ray-emitting energies, potentially producing infrared-only flares, whereas moderate guide fields allow particles to reach energies sufficient to produce both IR and X-ray emission. In the following sections, we use local 3D PIC simulations of reconnection with a guide field to investigate this picture.

%In contrast, reconnection in regions with strong guide fields yields softer particle spectra with lower maximum energies \citep{wernerUzdensky2017nonthermal, arnold2021electron, guo2021magnetic}, producing infrared-only flares. Because these regions can coexist within the same orbiting structure, this scenario naturally explains why X-ray flares are always accompanied by infrared emission, while many infrared flares lack X-ray counterparts.

%This orbiting flux tube scenario connects global accretion dynamics to kinetic-scale particle acceleration. GRMHD simulations determine where magnetic energy is stored and transported, instabilities generate the conditions necessary for reconnection, and kinetic processes within those reconnection layers accelerate particles and produce synchrotron emission. This framework motivates the investigation of how magnetic geometry influences particle acceleration in relativistic reconnection, which we explore in the following sections.

\section{Simulation Setup} \label{sec:style}

We perform our simulations using the \textsc{TRISTAN v2} particle-in-cell (PIC) code \citep{hakobyan2024princetonuniversity}.\footnote{\url{https://princetonuniversity.github.io/tristan-v2/}} \textsc{TRISTAN v2} is a fully relativistic PIC code that self-consistently evolves Maxwell’s equations alongside the relativistic equations of motion for charged particles. %TRISTAN v2 employs a centred, second-order scheme—the accuracy standard adopted by most modern PIC codes—so truncation errors scale as ${(\Delta x,\Delta t)}^{2}$. Particle positions and velocities are interpolated to the grid each timestep, yielding charge \(\rho\) and current \(\boldsymbol{J}\) densities that feed Gauss’s and Ampère–Maxwell equations, thus closing the self-consistent field–particle loop.

%Our setup closely follows \citet{chernoglazov2023high}.
The simulation domain is initialized with a Harris current sheet in equilibrium, with \mbox{$\textbf{B}=B_0 \tanh(x/\delta_{\rm cs}){\hat{\textbf{y}}}+B_g {\hat{{\textbf{z}}}}$}. The current sheet half-thickness is \( \delta_{\rm cs} = 7\,d_e \), chosen to be wide enough to suppress noise-driven seeding of the tearing instability. The upstream uniform electron-ion plasma with temperature (\( T_{\rm up} / m_e c^2 = 10^{-4} \)) and density $n_0$ is represented by $3$ particles per cell, with the corresponding electron plasma skin depth $d_e=c/\sqrt{4\pi n_e e^2/m_e}$ resolved by $1$ cell. The mass ratio of electrons and ions is reduced to $m_i/m_e=5$.\footnote{This mass ratio still allows electrons to be ultra-relativistic while ions are trans-relativistic.} The upstream ion magnetization is set to \( \sigma_i = 2 \), corresponding to electron magnetization of \( \sigma_e = 10\). Within the current sheet, the plasma temperature is given by \( T_{\rm cs}/(m_e c^2) = 2\sigma_e / N_{\rm cs} \). Here, \( N_{\rm cs} \)=3 is the density contrast between the current sheet and the upstream plasma. The box size is $L_x \times L_y \times L_z = 1536\,d_e \times 3072\,d_e \times 3072\,d_e$, with the shortest dimension, $L_x$, across the sheet. Reconnection is triggered by removing thermal pressure at the midplane of the current sheet. In runs with a strong guide field, $B_g > 0.5 B_0$, we also set the guide field to zero in a localized region at the midplane of the current sheet to facilitate the onset of reconnection.

To ensure that reconnection-driven particle acceleration has sufficient time to fully develop and saturate, simulations are evolved for total durations   \( \geq 5\,L_y/c \). For each run, we consider the quasi-steady state phase for analysis, following the initial transient. The domain employs outflowing boundary conditions in the \( \pm \hat{y} \) directions to allow the downstream plasma to leave the domain. In the \( \hat{x} \) direction, a moving plasma injector continuously supplies magnetized inflow to replenish the magnetic field and plasma lost through reconnection. The boundaries in $\hat{z}$ are periodic. We conduct a parameter scan study over the range of the guide field to the reconnecting field, using values of \( B_g / B_0 = 0, 1/8, 1/4, 1/2, \) and \( 1 \). The timestep is set to $c\Delta t=0.45\Delta x$.
%where \( v_{A,0} \) is the Alfvén speed associated with the reconnecting field \( B_0 \)

 %The additional scaling with \( B_g / B_0 \) accounts for the slower reconnection and delayed particle energization that occur in strong guide field regimes, where energy conversion is less efficient and the onset of nonthermal acceleration is correspondingly prolonged.

\begin{figure}
    \hspace*{-2.5em}
    \vspace*{-1.0em}
    \includegraphics[width=0.5\textwidth]{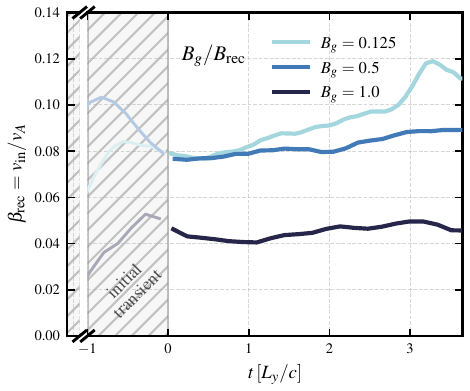}
    \caption{Evolution of the reconnection rate for different guide field strengths in the steady state. The systematic decrease of the reconnection rate for stronger guide field is demonstrated.}
    \label{fig:rec_rate}
\end{figure}

\section{Reconnection Morphology and Particle Acceleration as a Function of Guide Field} \label{sec:evolution}

We first examine how the guide field changes the reconnection dynamics and current sheet structure, then relate these changes to particle acceleration mechanisms and the resulting energy spectra.

\subsection{Reconnection dynamics and flux-rope structure}
\label{sec:reconnection_dynamics}

\begin{figure*}
    \centering
    \includegraphics[width=\textwidth]{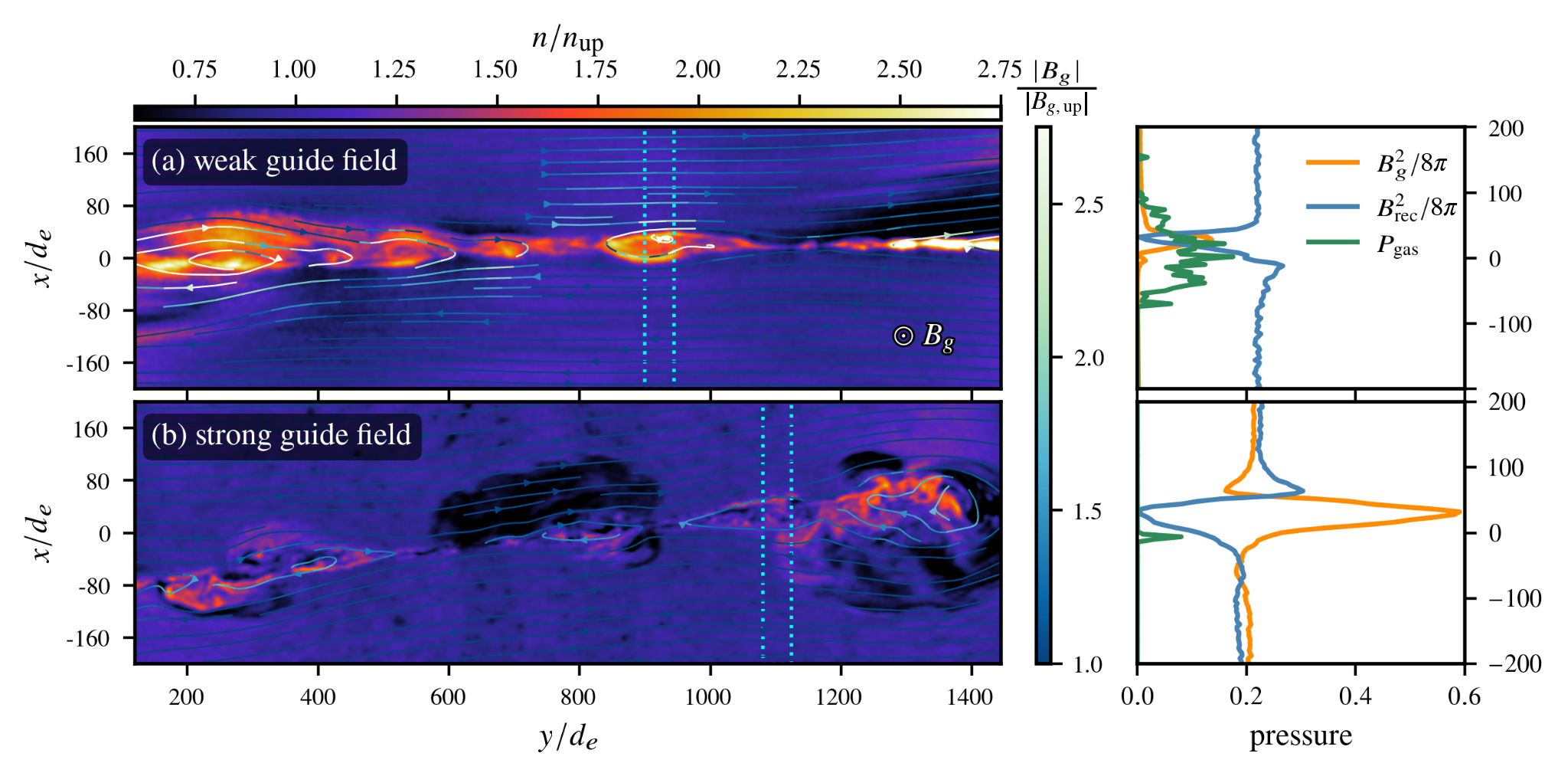}
    \caption{Cross-sections of representative flux ropes for weak (upper row, $B_g/B_0=1/8$) and strong (lower row, $B_g/B_0=1$) guide fields. The left column shows plasma density and magnetic field lines. The cyan dotted boundaries show the limit of the averaging slab used for the pressure profiles in the right column, which compare the reconnecting magnetic pressure, $B_{\rm rec}^2/8\pi$, the guide-field magnetic pressure, $B_g^2/8\pi$, and the gas pressure, $P_{\rm gas}$. Thermal gas pressure dominates the support of the weak-guide-field flux rope, with an appreciable contribution from the guide field. In the strong-guide-field case, guide-field pressure provides the dominant support, the interior is depleted of plasma, and the gas pressure is negligible.}
    \label{fig:spatial}
\end{figure*}

Fig.~\ref{fig:rec_rate} shows the evolution of the reconnection rate, $\beta_{\rm rec}\equiv v_{\rm in}/v_A$, where ${\bm v}_{\rm in}=c({\bf E}\times{\bf B})/B^2$ is the upstream inflow speed, where ${\bf E}$ is the reconnection-induced electric field, and $v_A$ is the Alfv\'en speed associated with the field which is undergoing reconnection. We define $\beta_A=v_A/c=[\tilde\sigma/(1+\tilde\sigma)]^{1/2}$ and $\tilde\sigma=B_0^2/[4\pi n (m_i+m_e) c^2+B_g^2]$. This definition highlights the distinct roles of the two field components: the guide field is advected downstream with the plasma and contributes to its effective inertia, while the reconnecting field provides the energy released during reconnection. In the weak guide field regime $\beta_{\rm rec}$ is essentially constant at around 0.1 \citep[e.g.][]{liu2015scaling, liu2017why}, dropping by a factor of two when $B_g/B_0=1$. The corresponding incoming magnetic energy flux $S_{\rm in} = v_{\rm in}B_0^2/(4\pi)$ therefore also decreases as $B_g$ increases. 

The guide field also changes the morphology of the layer. In the absence of a guide field the current sheet is subject to both the tearing instability in the reconnection plane and the relativistic drift-kink instability (RDKI). The RDKI corrugates the current sheet giving rise to ripples which vary along the current direction $z$. A guide field suppresses this instability \citep{zenitani2008role}. The stabilization comes from the magnetic tension which opposes the bending of the guide field together with the sheet.

For $B_g/B_0 \lesssim1/4$, the tearing mode fragments the layer into a turbulent chain of flux ropes which form, merge and are then advected away from the main reconnection region.
As the guide field increases, the tearing instability is also suppressed, though not completely eliminated \citep{zenitani2008role}: there are fewer structures produced and the layer becomes more coherent. The flux ropes lie on either side of the midplane and are aligned with the field on their respective sides of the layer. Since the reconnection component flips across the layer the ropes on either side are inclined in opposite directions with respect to the guide field and together they form a net-like structure \citep[see also][]{parsons2026coherentradioemissionflux}.

\begin{figure*}[t]
    \centering
    \includegraphics[width=\textwidth]{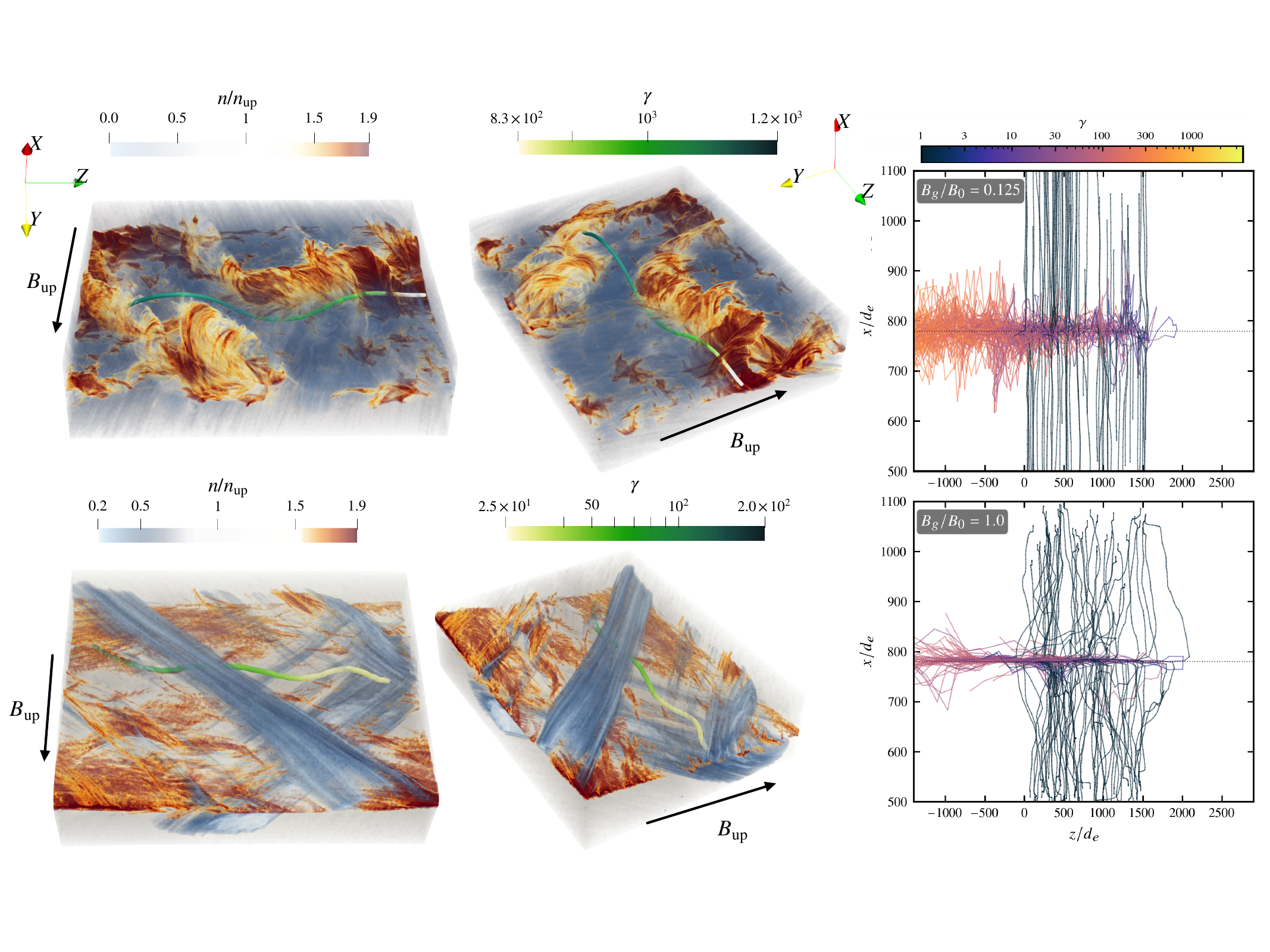}
    \caption{Three-dimensional reconnection structure and particle trajectories for weak (upper row, $B_g/B_0=1/8$) and strong (lower row, $B_g/B_0=1$) guide fields. The left and middle columns show plasma-density renderings from two viewing directions, with a representative energetic-particle trajectory colored by Lorentz factor. The particle reaches substantially higher energies in the weak-guide-field case. The right column shows the $x$-$z$ projections of a set of particle trajectories, with Lorentz factor encoded by color. These trajectories illustrate inflow, injection, and the subsequent contrast between escape into upstream free acceleration and advection within the flux ropes.}
    \label{fig:trajectory}
\end{figure*}

The guide field advected into the reconnection exhaust also changes the pressure support and the overall structure of the flux ropes. In the absence of a guide field, pressure balance with the upstream magnetic field is achieved largely through relativistically hot, dense plasma \citep{chernoglazov2023high}. Fig.~\ref{fig:spatial} demonstrates the pressure balance for two cross sections of representative flux ropes at a weak guide field ($B_g/B_0=1/8$) and a strong guide field ($B_g/B_0=1$). To quantify the pressure balance within the plasmoids, we take the average pressure over the finite-width slab shows in the 2D snapshots. For the weak guide field case the ropes remain overdense, contain most of the downstream plasma and as can be seen from the right-hand column of the 1D plots of the pressure components across the plasmoid, are supported primarily by thermal pressure.\footnote{Following \cite{chernoglazov2023high} the gas pressure is calculated by taking moments of the distribution function $f_s$ for species $s$ in the Eckart frame $U_s^\mu=N_s^\mu/\sqrt{-N_{\nu,s}N_s^\nu}$, where $N^\mu_s \equiv \int f_s (u^\mu/u^0) d^3 u$ with ${\bm u}=\gamma {\bm \beta}$ being 4-velocity. The pressure tensor $P_s^{\mu\nu}$ is the spatial projection of the stress-energy tensor $T_s^{\mu\nu}=\int f_s(p^\mu p^\nu/p^0)\,d^3p$, and $p^\mu=m_s u^\mu$.} The guide field pressure $B_{g}^2/8\pi$ is already a significant contributor and the reconnecting field pressure $B_{\rm rec}^2/8\pi$ is zero within the rope. In the case of a strong guide field ($B_g/B_0=1$) the guide field pressure is the dominant contributor to the support of the rope interior. The plasma is pushed out towards the edges and a magnetically supported void forms. 

The $3$D density renderings in Fig.~\ref{fig:trajectory} also show a further distinction which is relevant to particle escape. In the weak guide field case (top row) we see the formation of large plasmoids which form $3$D flux ropes with highly bent and corrugated axes as a result of the MHD kink instability (as previously seen in studies of antiparallel reconnection \citealt{guo2021magnetic, chernoglazov2023high}). The ropes have a finite extent along $z$ with collapsed current sheet regions between them where reconnection and particle injection take place. In the strong guide field case the ropes are much more coherent over larger distances along the guide field with no obvious axial termination in the region shown. This increased axial coherence is consistent with the guide field suppressing large-scale kinking \citep{guo2021magnetic} and thus changing the geometry through which particles injected at the X-point can escape into the upstream region.

By suppressing both the kinking and the oblique interaction of the flux ropes which lead to turbulence in the weak guide field layer \citep{guo2021magnetic}, the guide field also acts to limit the fragmentation of the plasmoids.

\subsection{Particle injection and free acceleration}
\label{sec:injection_free_acceleration}

As discussed in Section~\ref{sec:accretion}, particle energization proceeds in two stages: injection at X-points, which accelerates particles to $\gamma\sim\sigma_e$, followed by free acceleration in the upstream region, which can extend the distribution to $\gamma\gg\sigma_e$. \citet{Sironi2022} and \citet{chernoglazov2023high} argued that passage through X-points is a necessary prerequisite for further acceleration to the highest energies. Injection can also occur through other processes, such as pick-up acceleration, whereas for strong guide fields injection by the non-ideal electric field dominates \citep{french2023particle}.

In a weak guide field regime, after injection, particles can escape from flux ropes of finite axial extent and gain energy from the reconnection electric field as they bounce between the two converging upstream flows \citep{zhang2021fast}. The extended, coherent ropes in the strong-guide-field regime restrict this escape route. The right-hand panels of Fig.~\ref{fig:trajectory} compare time evolutions of particles in these two regimes. Initially, particles are advected into the layer at non-relativistic speed $c \beta_{\rm in}$ and undergo injection up to $\gamma \sim\sigma_e$. After injection, particles are advected into the flux ropes. In the strong-guide-field case, most particles remain trapped in these ropes and are advected out of the simulation domain without substantial further acceleration. In the weak-guide-field case, a fraction of particles escape the ropes due to their finite axial extent and undergo approximately linear energy growth with time. Their increasing Larmor radii produce progressively larger excursions across the sheet in $x$, while the particles drift along $z$, parallel to the reconnection electric field, gaining energy.

While the flux-rope topology limits access to free acceleration, a separate effect, the lower reconnection rate, limits the energy-gain rate of particles that do enter this phase. The representative trajectories in the middle column of Fig.~\ref{fig:trajectory} show particles gaining energy while moving along the reconnection electric field and bouncing across the sheet, consistent with the mechanism described by \citet{zhang2021fast}. Over a similar displacement comparable to $L_z$, the particle in the weak-guide-field case gains approximately twice as much energy as the particle in the strong-guide-field case (see Fig. \ref{fig:trajectory}, for the weak-guide-field case $\Delta\gamma \approx 400$, and for the strong-guide-field case $\Delta\gamma \approx 200$). For acceleration predominantly along the reconnection electric field, the expected energy gain is
\[
m_ec^2\Delta\gamma\simeq |e|\beta_{\rm rec}\beta_A B_0\Delta z.
\]
The lower energy gain in the strong-guide-field case reflects mainly the factor-of-two decrease in the reconnection rate (Fig.~\ref{fig:rec_rate}): $\beta_A$ is lower by only a factor of $\approx1.3$ at $B_g/B_0=1$ compared to the weak-guide-field regime, so the expected ratio of energy gains is $\approx2.5$.

The resulting electron energy distributions are shown in the upper panel of Fig.~\ref{fig:spectra}. They are approximately broken power laws, ${\rm d}N/{\rm d}\gamma\propto\gamma^{-p}$, with a break near $\gamma\approx\sigma_e$ and a harder spectrum below the break. Both portions of the distribution become softer as the guide field increases. The low-energy power-law is formed by particle injection into the acceleration zone, with the power-law index \mbox{$p\approx1$} for a weak-to-moderate guide field. The extended high-energy tail is produced by particles that escape into the upstream region and undergo free acceleration. As the guide field increases, this tail steepens from $p\approx2$ to $p\approx3.5$ and its energy extent decreases, consistent with reduced access to sustained free acceleration and lower energy gains during that phase.
In Section~\ref{sec:spectra}, we calculate how these changes in the particle distributions modify the synchrotron emission.

\section{Synchrotron Emission of Reconnection-Accelerated Particles} \label{sec:spectra}

In this section, we compute the synchrotron emission of the particles accelerated in magnetic reconnection for different guide fields  (Section~\ref{sec:evolution}) by using their distributions in the quasi-steady state (Section~\ref{sec:style}), and discuss its implications for the flares of Sgr~A*. 
%For weak-to-moderate guide field, the spectra extend into the X-ray band, whereas for strong guide field they fall steeply below X-ray energies, consistent with infrared-only flares.

\subsection{Emission model}
\label{sec:emission_model}

The synchrotron drag force on an ultra-relativistic particle is approximately
\begin{equation}
\begin{aligned}
{\bm F}_{\rm rad} &\approx -\frac{\sigma_T}{4\pi}\gamma^2 B_{\rm eff}^2 {\bm \beta},\\
B_{\rm eff}^2 &= ({\bm E}+{\bm \beta}\times{\bm B})^2-({\bm \beta}\cdot{\bm E})^2.
\label{eqn:cooling}
\end{aligned}
\end{equation}
Here $B_{\rm eff}$ is the effective transverse field strength, which in the ultra-relativistic limit with small electric field reduces to $B \sin\theta$. The pitch angle $\theta$ of a particle with momentum ${\bm p}$ is defined by 
\begin{equation}
    \cos\theta = \frac{{\bm p}\cdot{\bm B}}{|{\bm p}||{\bm B}|}.
\end{equation}
The same $B_{\rm eff}$ accounts for each particle's pitch angle and determines both its synchrotron power and its characteristic photon energy. We use it to compute the spectra shown below and so retain the effects of particle anisotropy with respect to the field. 

\begin{figure}
    \centering
    \includegraphics[width=0.45\textwidth]{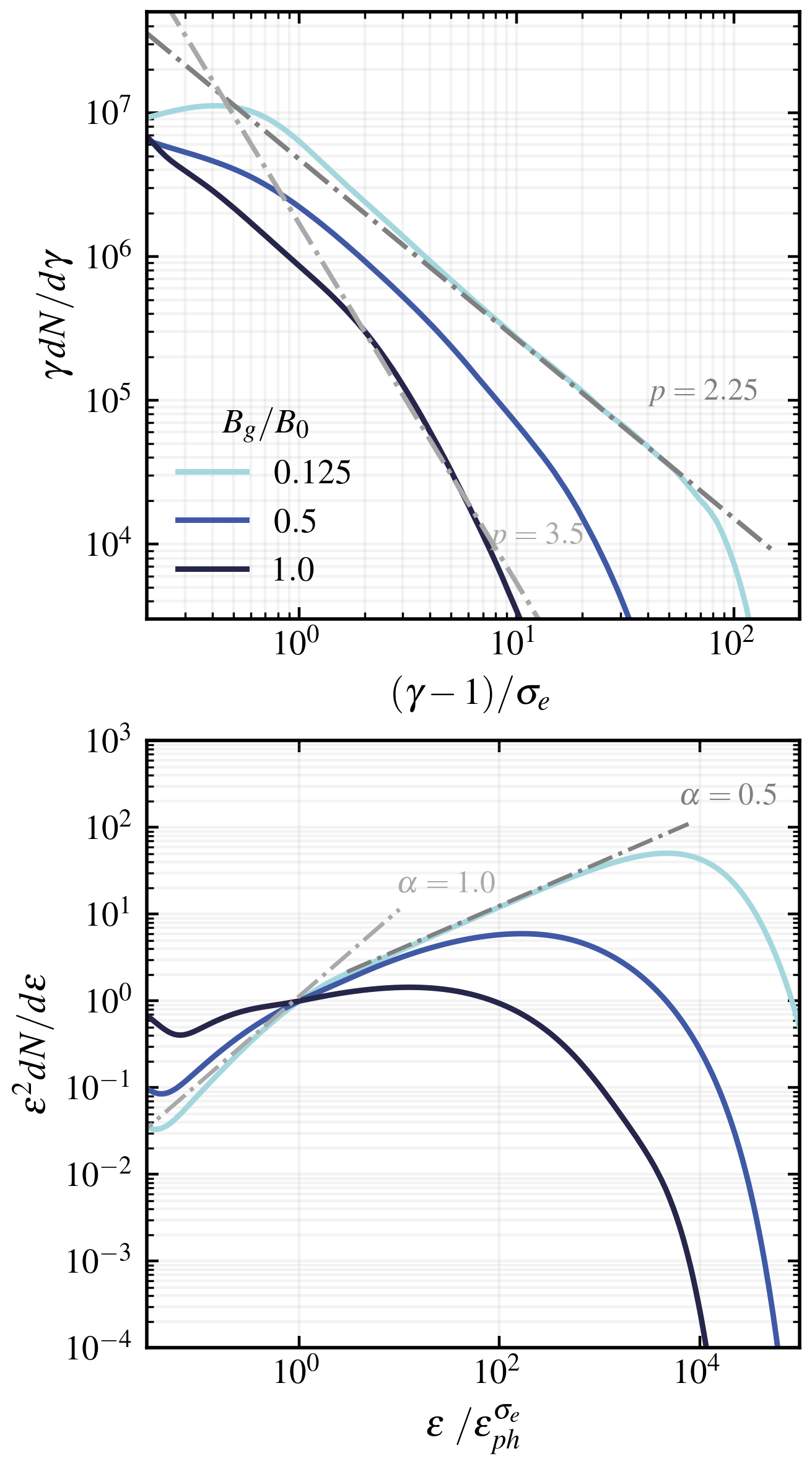}
    \caption{Particle energy spectra (upper panel) and synchrotron spectra (lower panel) for $B_g/B_0=1/8$, $1/2$, and $1$. The upper panel shows the particle distribution function, $\gamma\,{\rm d}N/{\rm d}\gamma$. The lower panel shows the synchrotron spectral energy distribution, $\varepsilon^2 f_\varepsilon$ ${\bm \sim \nu F_\nu}$. The break in the power law of the photon spectra is at $\varepsilon\approx\varepsilon_{\rm ph}^{\sigma_e}$  corresponding to the energy of photons emitted by electrons with $\gamma=\sigma_e$. The photon spectrum above this reference energy probes the energy range and spectral hardness of the freely accelerating particle population. The finite size of the simulation domain limits the maximum particle and photon energies. For current sheets of realistic size, we expect the photon spectrum to cut off at the synchrotron burnoff limit, which is a few MeV.}
    \label{fig:spectra}
\end{figure}

To obtain the photon distribution function, we distribute each particle's radiated power over photon energies using the synchrotron kernel evaluated for its effective transverse magnetic field, $B_{\rm eff}$ \citep{Rybicki1979}. Resulting photon spectra are shown in the lower panel of Fig.~\ref{fig:spectra}. The photon energies are normalized to $\varepsilon_{\rm ph}^{\sigma_e} \equiv \varepsilon_{\rm ph}(\sigma_e)$, which is the value of $\varepsilon_{\rm ph}(\gamma)$ evaluated for $\sin\theta = 1$ in the upstream field $B_0$. For parameters characteristic of Sgr~A*,
\begin{equation}
\varepsilon_{\rm ph}^{\sigma_e}\sim2\,\mathrm{eV}\left(\frac{B}{30\,\mathrm{G}}\right)\left(\frac{\sigma_e}{2\times10^3}\right)^2,
\end{equation}
which puts the electrons emitting in the $2.2\,\mu{\rm m}$ IR band at $\gamma\lesssim\sigma_e$, i.e. $\varepsilon/\varepsilon_{\rm ph}^{\sigma_e}\lesssim 1$, and those emitting in the 2-8 keV X-ray band at $\gamma\gg\sigma_e$, i.e. $\varepsilon/\varepsilon_{\rm ph}^{\sigma_e}\sim10^3$-$4\times10^3$, or $\gamma\sim30$--$60\,\sigma_e$.
%For $\sigma_e\sim10^3$ (Section~\ref{sec:accretion}) and $B=30\,$G, $\varepsilon_{\rm ph}^{\sigma_e}\approx0.5\,$eV, which places the $2.2\,\mu$m band (IR) at $\varepsilon/\varepsilon_{\rm ph}^{\sigma_e}\approx1$ and the $2$--$8\,$keV band (X-rays) at $\varepsilon/\varepsilon_{\rm ph}^{\sigma_e}\sim 10^4$.

\subsection{Guide-field dependence and comparison with flares}
\label{sec:spectra_bg}

We characterize the photon spectra by their local slope $\alpha$, defined by $\varepsilon^2 f_\varepsilon\propto\varepsilon^\alpha$. For an isotropic power-law particle distribution, ${\rm d}N/{\rm d}\gamma\propto\gamma^{-p}$, the corresponding photon slope is $\alpha=(3-p)/2$ \citep{Rybicki1979}. Our spectra include the effects of particle anisotropy, and the energy dependence of the pitch-angle distribution, quantified by $\langle\sin^2\theta\rangle$, introduces departures from this relation (Sec.~\ref{sec:anisotropy}). These corrections are modest, however, and the isotropic estimate provides a reasonable description of the spectra. 

For weak-to-moderate guide fields, the spectrum rises with $\alpha\approx1$ up to $\varepsilon\approx\varepsilon_{\rm ph}^{\sigma_e}$, consistent with the hard particle spectrum ${\rm d}N/{\rm d}\gamma\propto\gamma^{-1}$ at $\gamma<\sigma_e$. This component is produced by particle injection (Section~\ref{sec:injection_free_acceleration}), which operates at all guide-field strengths and supplies IR-emitting electrons with $\gamma\lesssim\sigma_e$. As the guide field increases, the low-energy photon spectrum flattens, reflecting a steeper particle spectrum at the corresponding energies, with $\alpha\approx0.5$ for $B_g/B_0=1$. For our fiducial parameters, the IR band lies at $\varepsilon_{\rm IR}\lesssim\varepsilon_{\rm ph}^{\sigma_e}$, where the $B_g/B_0=1$ case produces a spectral slope consistent with those observed in IR flares, $\alpha=0.5\pm0.2$ \citep{abuter2021constraining}.

The high energy power-law component of the photon spectrum probes electrons with $\gamma>\sigma_e$ and so reflects the efficiency of continued acceleration once the particles have escaped from the flux ropes. For weak guide fields the component is hard, rising with $\alpha\approx0.5$, which is consistent with efficient nonthermal acceleration. As $B_g/B_0$ increases the spectrum softens in accordance with the steepening of the particle tail (upper panel of Fig.~\ref{fig:spectra}; \citealt{Karavola2026}). At $B_g/B_0=1$ the photon spectrum is approximately flat, $\alpha\approx0$, over $1\lesssim\varepsilon/\varepsilon_{\rm ph}^{\sigma_e}\lesssim10^2$, before the high-energy cutoff. For still stronger guide fields we would expect the high energy tail to steepen further. So reconnection with weak guide fields ($B_g/B_0\lesssim1/8$) produces spectra that are too hard to be consistent with the observed X-ray slopes, whereas reconnection with $B_g/B_0\sim1$ gives $\alpha\sim0$, matching the slope of observed X-ray flares. For $B_g/B_0\gg1$ we would instead expect predominantly IR flares with no detectable X-ray counterpart.

One caveat is that the particle spectra in our $B_g/B_0=1$ simulations do not extend to the $\gamma\approx30$--$60\,\sigma_e$ required to explain the X-ray flares for our fiducial parameters. We expect that with larger simulation boxes we will see a higher particle energy cutoff and hence the photon spectra will extend into the X-ray regime at $\varepsilon\sim10^3$--$4\times10^3\,\varepsilon_{\rm ph}^{\sigma_e}$. An increase in the cutoff with system size has been demonstrated in the case of zero guide field \citep{zhang2021fast} and we will look at whether this also occurs at stronger guide fields in future work. We expect that the particles will continue accelerating with the same efficiency up the Lorentz factors at which the cooling force becomes dynamically important near the synchrotron burnoff limit, $\gamma\sim\gamma_{\rm syn}$, with an exponential cutoff at higher energies \citep[e.g.,][]{chernoglazov2023high}. For $\sigma \approx 1$ and $B_g/B_0 = 1$, our results give a reconnection rate of $v_{\rm rec}/c \approx 0.04\sqrt{\tilde{\sigma}/(1+\tilde{\sigma})} \approx 0.03$. The maximum synchrotron photon energy, corresponding to $\gamma_{\rm syn}$, is then $\varepsilon_{\rm max} \sim 160\,\mathrm{MeV}\,(v_{\rm rec}/c) \approx 5\,\mathrm{MeV}$ \citep{Cerutti2013,chernoglazov2023high}.

\subsection{Pitch-angle anisotropy}
\label{sec:anisotropy}

\begin{figure}
    \includegraphics[width=\columnwidth]{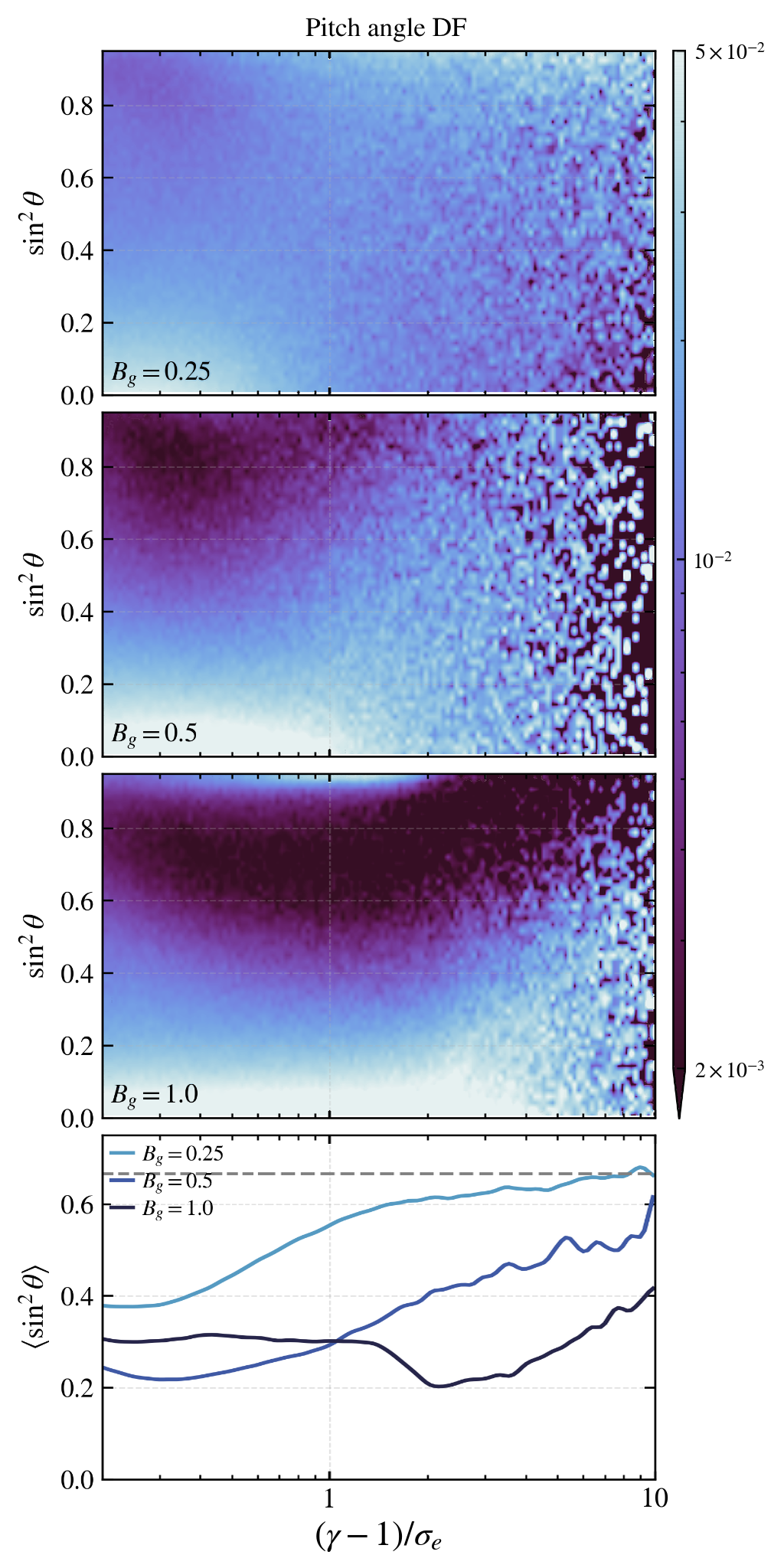}
    \caption{
    Pitch-angle distributions as a function of particle energy for three guide-field strengths: $B_g/B_0=0.25$, $0.5$, and $1.0$, from top to bottom in the upper three panels. The bottom panel shows the corresponding energy-dependent averages $\langle\sin^2\theta\rangle$, with the dashed horizontal line marking the isotropic value $\langle\sin^2\theta\rangle=2/3$.} %\red{ Fig.~\ref{fig:spectra} shows $B_g/B_0=1/8$ rather than $1/4$}}
    \label{fig:pitch_anisotropy}
\end{figure}

Particle pitch angle anisotropy will affect the beaming, detectability, spectrum and polarization of the flare emission. Such anisotropy tends to arise in magnetically dominated reconnection and turbulence and is a reflection of the acceleration geometry and the local magnetic structure \citep{comisso2019interplay, comisso2023pitch, comisso2024concurrent}. We examine its effect on the emission using $\langle\sin^2\theta\rangle$, with smaller values indicating stronger alignment with the magnetic field.

Figure~\ref{fig:pitch_anisotropy} shows pitch-angle distributions as a function of particle energy for different guide-field strengths. This is consistent with particles bouncing between converging upstream flows, although lower-energy particles show moderate alignment with the magnetic field. As the guide field strength increases the distribution becomes increasingly anisotropic.  For $B_g/B_0\gtrsim1/2$, acceleration occurs preferentially along the guide field, with parallel electric fields dominating the energization \citep[see also][]{wang2016mechanisms, mccubbin2022characterizing, comisso2023pitch}. The anisotropy is energy dependent: $\langle\sin^2\theta\rangle$ increases with particle energy at all guide-field strengths. For weak guide fields, the distribution is broad, with $\langle\sin^2\theta\rangle\approx2/3$ above $\gamma\sim\sigma_e$, corresponding to particles becoming nearly isotropic at high energies (see also \citet{comisso2023pitch}). For $B_g/B_0=1/2$, $\langle\sin^2\theta\rangle$ rises from $\approx0.2$--$0.3$ below $\gamma\sim\sigma_e$ to $\approx0.5$ at $\gamma\approx(5$--$10)\sigma_e$, whereas for $B_g/B_0=1$ it remains within $\approx0.2$--$0.4$, with mild increase at above $\gamma\approx 4\sigma_e$. This trend is consistent with the two acceleration stages described in Section~\ref{sec:injection_free_acceleration}: injection by non-ideal electric fields, which dominate at strong guide fields, produces field-aligned particles at $\gamma\lesssim\sigma_e$, while the subsequent free acceleration leads to a broader pitch angle distribution at higher energies. %Where free acceleration is suppressed at $B_g/B_0=1$ the distribution remains anisotropic.

Pitch angle anisotropy affects both the angular distribution and the spectrum of the synchrotron emission. For a particle distribution $N(\gamma)\propto\gamma^{-p}$ with $\langle\sin^2\theta\rangle\propto\gamma^m$, the photon spectrum slope is $\alpha=(3-p+m)/(2+m/2)$, reducing to $(3-p)/2$ for $m=0$. This correction is modest in our simulations. For example, at $B_g/B_0=1/4$ the anisotropy grows with energy as $m\approx0.2$ near $\gamma\sim\sigma_e$. For a representative tail slope $p=2.25$, this raises the photon slope from $\alpha\approx0.38$ to $\approx0.45$. %The linear polarisation degree $\Pi_{\rm lin}=(p+1)/(p+7/3+m/3)$ is also only very slightly modified. Polarimetric observations, which already reveal rotating polarization during flares \citep{gravity2018detection}, can therefore help constrain the magnetic geometry and reconnection regime in the inner accretion flow.
Anisotropic beaming alone is not likely to hide strong X-ray emission from weak guide field reconnection as the particles which are emitting the X-rays are nearly isotropic. Matching the observed flare spectra favors guide fields comparable to the reconnecting field, $B_g/B_0\sim1$.

\section{Discussion}

In this work, we investigate mildly relativistic magnetic reconnection at the boundaries of flux tubes expelled during magnetic flux eruptions as a particle-acceleration mechanism for multiwavelength flares from Sgr~A*. We show that reconnection with guide fields comparable to the reconnecting field produces spectral slopes consistent with flare observations: a gently rising IR spectrum, $\alpha\approx0.5$, within the observed $\alpha=0.5\pm0.2$, and a flat spectrum, $\alpha\approx0$, above $\gamma\sim\sigma_e$, matching the slope of observed X-ray flares. Here, IR emission comes from electrons energized during injection near reconnection X-points, while X-rays are produced by particles that gain further energy by bouncing between the two converging upstream flows. Reconnection with weak guide fields produces spectra that are too hard in both bands. Current sheets at flux-tube boundaries can naturally host guide fields comparable to or exceeding the reconnecting field. Where $B_g\gg B_0$, we expect the free-acceleration phase to be suppressed, producing IR-only flares. 

Another promising way of forming large-scale current sheets is emergence of intermittent structures in large-amplitude turbulence \citep[e.g.,][]{Chernoglazov2021}. Previous studies have primarily identified their role in injecting particles to Lorentz factors $\gamma\sim\sigma_e$ \citep{comisso2019interplay}, but this apparent restriction may reflect the limited scale separation in existing simulations. If these sheets also support continued acceleration to higher energies, they could connect the reconnection and turbulence scenarios explored here and in our companion paper (Gorbunov et al., in preparation).

Our model of radiation from magnetic reconnection includes the pitch-angle anisotropy of the emitting electrons and can serve as a subgrid prescription for computing anisotropic synchrotron emission when post-processing global GRMHD simulations. An illustrative example of application of our model is at the boundaries of relativistic jets, where large-scale current sheets can form and anisotropic emission has been shown to help explain the observed limb brightening \citep{Tsunetoe2025}.

Our study has several limitations. First, for guide fields comparable in strength to the reconnecting field, we must determine how the maximum particle energy scales with system size and whether particles can be efficiently accelerated to energies high enough to emit synchrotron X-rays. Second, we need to explore a broader range of plasma magnetizations expected in magnetic eruptions, including $\sigma_i<1$, where the results may be more sensitive to the ion-to-electron mass ratio. We will address these questions in future studies.

\begin{acknowledgments}
SM and AP thank Joe Michail, Darryl Haggard, Zach Sumners, Nicole Ford, and Sera Markoff for fruitful discussions during the ISSI workshop on Sgr A* flares. This research was supported by the International Space Science Institute (ISSI) in Bern through ISSI International Team project \#24-610, and we thank the ISSI team for their generous hospitality. This work was supported by the Simons Foundation (00001470; AP, AC, and BR) and facilitated by the Multimessenger Plasma Physics Center (MPPC; AP), NSF grant No.\ PHY-2629481. SSM and AP were partially supported by NASA through awards 80NSSC24K1238 and JWST-GO-07532.022-A, issued by the Space Telescope Science Institute, which is operated by the Association of Universities for Research in Astronomy, Inc., under NASA contract NAS 5-03127. AC acknowledges support from Schmidt Futures, the Martin A.\ and Helen Chooljian Member Fund, and the Fund for Memberships in Natural Sciences during his appointment at the IAS. AP additionally acknowledges support from an Alfred P.\ Sloan Fellowship and a Packard Foundation Fellowship in Science and Engineering. SSM acknowledges Andrew Saydjari for valuable discussions and support. B.R. acknowledges the support of the Natural Sciences and Engineering Research Council of Canada (NSERC) funding reference numbers RGPIN-2023-04844 and ALLRP 592744. B.R. is supported by the Canadian Space Agency (23JWGO2A01).

Computing resources were provided and supported by the Division of Information Technology at the University of Maryland (Zaratan cluster). Some computations were run on the FASRC Cannon cluster, supported by the FAS Division of Science Research Computing Group at Harvard University. This research is also part of the Frontera computing project \citep{Frontera} at the Texas Advanced Computing Center (LRAC-AST21006). Additional computational resources resources and services used in this work were partially provided by facilities supported by the VSC (Flemish Supercomputer
Center), funded by the Research Foundation Flanders (FWO) and the Flemish Government -- department EWI, and by SciNet, Compute Ontario and the Digital Research Alliance of Canada (alliancecan.ca), compute allocation rrg-ripperda.

\end{acknowledgments}

\bibliography{sgra_flares}{}
\bibliographystyle{aasjournalv7}

\end{document}